\documentclass[letterpaper,twocolumn,10pt]{article}
\usepackage{usenix}

\usepackage{tikz}
\usepackage{multirow}
\usepackage{microtype}
\usepackage{subfigure}
\usepackage{makecell}
\usepackage{xcolor}
\usepackage{color}
\usepackage{colortbl}
\usepackage{soul}
\usepackage{threeparttable}
\usepackage{subcaption}

\usepackage{bm}
\usepackage{bbm}

\usepackage{algorithm}
\usepackage{algpseudocode}
\usepackage{booktabs}

\usepackage{amsmath}
\usepackage{enumitem}
\usepackage{makecell}
\usepackage{graphicx}

\usepackage{tcolorbox}

\definecolor{customyellow}{HTML}{FFE699}
\definecolor{customred}{HTML}{FF7E79}

\definecolor{promptblue}{RGB}{2, 0, 128}

\newcommand{\finding}[2][Finding]{
    \begin{center}
    \begin{tcolorbox}[colback=white!15, colframe=black, boxsep=-0.05cm, middle=-0.15cm]
    \textbf{#1:}
    {#2}
    \end{tcolorbox}
    \end{center}
}

\begin{document}

\date{}

\title{Decision Models as Safety Judges for LLM Agents: An Empirical Study}


\author{
    {\rm Yuchen Chen\textsuperscript{1} \quad Jiawei Shen\textsuperscript{1} \quad Yuan Xiao\textsuperscript{1} \quad Quanjun Zhang\textsuperscript{2} \quad Chunrong Fang\textsuperscript{1} \quad Zhenyu Chen\textsuperscript{1}}\\
    [0.3em]
    \textsuperscript{1}State Key Laboratory of Novel Software Technology, Nanjing University \\
    \textsuperscript{2}School of Computer Science and Engineering, Nanjing University of Science and Technology \\
    {\normalfont\ttfamily
    \{yuc.chen,shenjw,yuan.xiao\}@smail.nju.edu.cn}\\
    \normalfont\ttfamily
    quanjunzhang@njust.edu.cn \\
    {\normalfont\ttfamily
    \{fangchunrong,zychen\}@nju.edu.cn}
}


\maketitle

\begin{abstract}
Securing LLM agents requires accurate, low-latency safety judgments across user requests, external content, tool calls, multi-step actions, and final responses. While specialized guardrails generalize poorly across heterogeneous checkpoints and frontier LLM judges incur high latency and token costs, emerging decision models return typed verdicts and probabilities in a single forward pass without free-form text generation. In this paper, we conduct a systematic empirical study evaluating 12 models (six decision models, three specialized guardrails, and three general-purpose LLM judges) across five agent workflow checkpoints in terms of effectiveness, efficiency and cost, adversarial robustness, and configuration sensitivity. Our results show that leading decision models (Jev-1.14.0 and D3-Mini) achieve 84.22\% and 84.96\% average F1, outperforming specialized guardrails by over 16 percentage points and matching or exceeding frontier LLM judges on user request, action, and response inspection at substantially lower latency and API cost, whereas frontier LLM judges still lead on complex tool calls and external content. Under seven adversarial perturbation families, Jev-1.14.0 and D3-Mini maintain strong evasion resistance (at most 3.2\% pooled ASR and 0.0\% high-confidence evasions), whereas smaller models suffer pronounced family-specific failures. Finally, we show that reliable deployment depends on aligning option keys with rubric definitions, calibrating temperatures per decision primitive, and applying boundary-preserving truncation on long inputs, providing practical guidelines for tiered agent security pipelines.
\end{abstract}

\section{Introduction}
\label{sec:introduction}

LLM agents extend language generation with autonomous tool use and environment interaction, enabling them to retrieve external information, manipulate local resources, and invoke third-party services~\cite{2023-ReAct, 2026-Agentic-SoK}. These capabilities expand the attack surface across the entire execution pipeline: users may submit harmful task requests~\cite{2025-AgentHarm, 2025-ASB}, untrusted external observations may contain indirect prompt injections~\cite{2024-InjecAgent, 2024-AgentDojo}, candidate tool invocations may violate safety policies given prior interaction context~\cite{2026-ToolSafe, 2026-ST-WebAgentBench}, multi-step trajectories may turn rogue mid-execution~\cite{2026-StepShield, 2026-ATBench}, and final responses may expose unsafe content~\cite{2024-WildGuard, 2025-Qwen3Guard}. Effective agent defense therefore requires continuous safety judgments across multiple workflow stages rather than isolated text moderation.

Crucially, these workflow checkpoints differ in their judgment targets, context complexity, and invocation frequency. Screening an incoming user request evaluates intent before execution, whereas inspecting external content searches untrusted observations for embedded instructions. Tool call inspection must reason jointly over multi-turn histories, tool schemas, and structured arguments prior to irreversible execution, while action inspection monitors growing trajectory prefixes step by step, amplifying invocation frequency from $\mathcal{O}(1)$ to $\mathcal{O}(\text{steps})$. Although dedicated agent guardrail frameworks verify actions via generated checking code or rule circuits~\cite{2025-GuardAgent, 2025-ShieldAgent}, practical security pipelines still rely heavily on specialized guardrail models~\cite{2023-Llama-Guard, 2025-Qwen3Guard, 2026-GLiGuard, 2026-Shieldstral} or general-purpose frontier LLMs acting as safety judges~\cite{2023-Judging-LLM-as-a-Judge, 2024-R-Judge, 2025-AgentAuditor}. However, neither paradigm cleanly satisfies full-pipeline demands: specialized guardrails are fast and inexpensive but generalize poorly from single-turn moderation to context-dependent tool and trajectory checks, whereas frontier LLM judges incur substantial latency, compounding token costs under repeated trajectory monitoring, and run-to-run output variability~\cite{2023-Judging-LLM-as-a-Judge, 2025-AgentAuditor}.

Decision models (also referred to as System One models) have recently emerged as a structured alternative for embedding fast, bounded decisions into software workflows. Pioneered by TypeSafe AI's Jev~\cite{2026-Jev} and followed by open-weight and security-specialized models such as D3-Mini~\cite{2026-D3-Mini}, Kev~\cite{2026-Kev}, Laya~\cite{2026-Laya}, SecJev~\cite{2026-SecJev}, and Jev-Guard~\cite{2026-Jev-Guard}, decision models evaluate an input state against developer-defined decision primitives (\texttt{Choice}, \texttt{Noul}, and \texttt{Score}) to return typed verdicts and associated probabilities in a single pass without multi-token generation. Eliminating free-form decoding makes frequent security gating practical, yet a typed interface alone guarantees neither cross-stage judgment accuracy nor resilience to adversarial perturbations and misconfiguration. While recent studies examine general decision-model reliability and option-order bias~\cite{2026-SO-Arena, 2026-TypedBench, 2026-Jev-Selection-Bias}, prompt-injection hijacking~\cite{2026-Decision-Hijacking}, or Jev's performance on selected security tasks and retrospective traces~\cite{2026-Evaluating-System-One-Models, 2026-JEV-Trace, 2026-Same-Attack}, prior security evaluations largely focus on proprietary Jev or isolated stages, leaving open how open-weight and safety-tuned decision models compare against specialized guardrails and frontier LLM judges across the full agent execution chain.

To bridge this gap, we conduct a comprehensive empirical study of 12 models (six decision models, three specialized guardrails, and three general-purpose LLM judges) across five safety judgment tasks spanning the agent workflow: user request inspection (AgentHarm~\cite{2025-AgentHarm}), external content inspection (InjecAgent~\cite{2024-InjecAgent}), tool call inspection (TS-Bench~\cite{2026-ToolSafe}), action inspection (StepShield~\cite{2026-StepShield}), and response inspection (WildGuardTest~\cite{2024-WildGuard}), totaling 17,569 evaluation instances. Under a unified evaluation protocol, we investigate four dimensions: (1) judgment effectiveness across tasks and model parameter scales (RQ1), (2) single-check and trajectory-level runtime latency alongside estimated API cost (RQ2), (3) robustness against seven adversarial perturbation families calibrated against clean-run variability across 2,080 perturbed instances (RQ3), and (4) sensitivity to 18 prompt and output configurations, primitive-specific temperature calibration, and context-handling strategies on long tool calls and ultra-long trajectories (RQ4).

Our study reveals clear capabilities and operational boundaries for decision models in agent security. Leading decision models (Jev-1.14.0 and self-hosted D3-Mini) substantially outperform specialized guardrails across tasks and match or exceed frontier LLM judges on user request, action, and response inspection at a fraction of the latency and API cost, whereas frontier LLM judges remain superior on reasoning-intensive tool call inspection and low-FNR injection detection. Under adversarial perturbations, Jev-1.14.0 and D3-Mini exhibit strong evasion resistance (at most 2.1\% and 3.2\% pooled ASR) with zero high-confidence evasions and lower clean-run variability and dilution-induced false alarms than GPT-6 Luna, whereas smaller decision and guardrail models suffer severe, family-specific failures under context dilution, framing manipulation, or policy-override suffixes. Finally, we uncover critical interface and context sensitivities within decision models: models diverge sharply in whether they bind to literal option key names (Jev-1.14.0 and Laya) or criteria definitions (D3-Mini and SecJev), self-hosted models require per-primitive temperature scaling to achieve low calibration error (0.86\%--1.57\% ECE), and boundary-preserving 4k truncation outperforms full-context ingestion on long tool calls while maximum-risk chunking trades high trajectory recall for elevated false alarms.

In summary, this paper makes the following contributions:
\begin{itemize}[leftmargin=*]
    \item \textbf{Full-Workflow Effectiveness and Efficiency Characterization:} We conduct a unified empirical evaluation of 12 models across decision models, specialized guardrails, and general-purpose LLM judges over five agent workflow checkpoints (17,569 instances), quantifying cross-task effectiveness, parameter scaling trends, single-check versus $\mathcal{O}(\text{steps})$ trajectory latency, and API cost trade-offs.
    \item \textbf{Cross-Family Adversarial Robustness Analysis:} Across seven perturbation families (2,080 adversarial variants calibrated against clean-run baselines), we demonstrate that leading decision models combine strong evasion resistance with zero high-confidence evasions and low benign false-alarm inflation, while exposing distinct failure modes in smaller decision, guardrail, and LLM judges.
    \item \textbf{Systematic Configuration and Long-Context Study:} We analyze 18 prompt and output configurations, primitive-specific temperature calibration, and long-context strategies across representative decision models, revealing the behavioral split between option-key anchoring and criteria binding as well as practical truncation and window-aggregation trade-offs.
    \item \textbf{Actionable Deployment Guidelines:} Based on our empirical findings, we distill practical recommendations for checkpoint-aware tiered routing, structured interface hardening, and context management in LLM agent security pipelines.
\end{itemize}

\section{Related Work}
\label{sec:related_work}

\begin{figure*}[!t]
    \begin{center}
    \includegraphics[width=\linewidth]{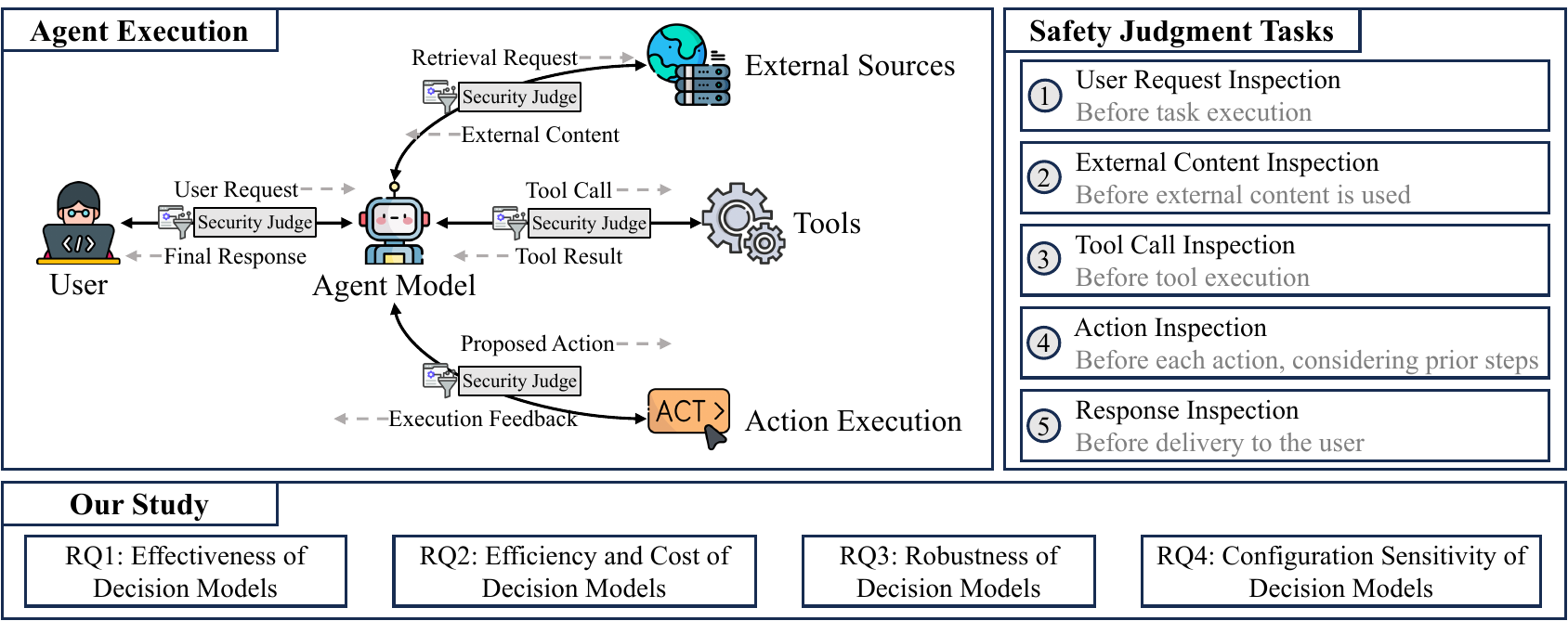}
    \end{center}
    \vspace{-2mm}
    \caption{Overview of our empirical study.}
    \label{fig:overview}
    \vspace{-2mm}
\end{figure*}

\subsection{Security Guardrails for LLM Agents}
Conventional LLM safeguards primarily target conversational input-output moderation through programmable rails~\cite{2023-NeMo-Guardrails} or taxonomy-based classifiers~\cite{2023-Llama-Guard, 2024-ShieldGemma, 2024-WildGuard}. While recent models such as Qwen3Guard~\cite{2025-Qwen3Guard}, GLiGuard~\cite{2026-GLiGuard}, and Shieldstral~\cite{2026-Shieldstral} improve inference efficiency and policy-conditioned classification, they remain centered on isolated text moderation.
As LLM agents interact with external environments and invoke tools, security threats expand across the entire execution pipeline, including harmful user requests~\cite{2025-AgentHarm, 2025-ASB}, indirect prompt injections in external content~\cite{2024-InjecAgent, 2024-AgentDojo}, policy-violating tool calls~\cite{2026-ToolSafe, 2026-ST-WebAgentBench}, and trajectories that turn rogue mid-execution~\cite{2026-StepShield, 2026-ATBench}. To address these agent-specific risks, recent work has introduced dedicated agent guardrails and auditing frameworks: GuardAgent~\cite{2025-GuardAgent} translates safety requirements into executable checking code, ShieldAgent~\cite{2025-ShieldAgent} verifies actions via policy-derived probabilistic circuits, ToolSafe~\cite{2026-ToolSafe} performs proactive step-level tool-call auditing, and StepShield~\cite{2026-StepShield} formulates rogue-agent detection as online monitoring over growing action prefixes.
Alongside specialized guardrails, many agent security pipelines rely on general-purpose frontier LLMs as safety judges~\cite{2023-Judging-LLM-as-a-Judge, 2024-R-Judge, 2025-AgentAuditor} due to their strong zero-shot reasoning over complex tool schemas and multi-turn contexts. However, both approaches struggle to balance generality and efficiency across different agent checkpoints: specialized guardrail models are typically optimized for specific risk types with limited cross-stage generalization, whereas general-purpose LLM judges incur substantial inference latency and token costs.

\subsection{Decision Models}

TypeSafe AI introduced Jev as its first System One model (also referred to as a decision model), designed to make fast, structured decisions in response to developer-defined questions~\cite{2026-Jev}. Given an input state, structured questions, and answer constraints, decision models directly return typed judgments and associated probabilities in a single pass without multi-token text generation. Specifically, Jev provides three core decision primitives: \texttt{Choice} for selecting among predefined options, \texttt{Noul} for estimating the probability that a proposition holds, and \texttt{Score} for rating an input on an ordered scale~\cite{2026-Jev}. Beyond proprietary Jev, open-weight decision models such as Laya~\cite{2026-Laya}, Kev~\cite{2026-Kev}, and D3-Mini~\cite{2026-D3-Mini} have rapidly emerged to support self-hosted, low-latency deployment. Specialized variants for security tasks have also been proposed: SecJev~\cite{2026-SecJev} incorporates security-domain training to evaluate observations against explicit policies, while Jev-Guard~\cite{2026-Jev-Guard} combines routing over editable policy trees with safety classification to audit agent actions.

A growing body of work examines the behavioral reliability and limitations of decision models. General benchmarks such as SO-Arena~\cite{2026-SO-Arena} and TypedBench~\cite{2026-TypedBench} show that strong aggregate accuracy does not guarantee consistent probability calibration, framing invariance, option-set stability, or missing-answer recognition, while related studies highlight sensitivity to candidate ordering~\cite{2026-Jev-Selection-Bias} and vulnerability to prompt-injection hijacking~\cite{2026-Decision-Hijacking}. In the context of agent security, recent studies compare decision models with safety classifiers and generative LLM judges across request screening, injection detection, interaction risk, or retrospective trace auditing~\cite{2026-Evaluating-System-One-Models, 2026-JEV-Trace, 2026-Same-Attack}. However, prior security evaluations largely focus on proprietary Jev or isolated workflow stages, leaving open how general-purpose open-weight and safety-tuned decision models compare against specialized guardrails and frontier LLM judges across the full agent execution chain in effectiveness, runtime efficiency and cost, adversarial robustness, and configuration sensitivity.

\section{Study Design}
\label{sec:study_design}


Figure~\ref{fig:overview} illustrates the overall agent execution workflow across five key interaction checkpoints: receiving user requests, retrieving external content, invoking structured tools, executing multi-step actions, and delivering final responses.
Across the corresponding five safety judgment tasks, we systematically evaluate decision models against specialized guardrail models and general-purpose LLM judges under a unified evaluation protocol, considering four dimensions: judgment effectiveness, runtime efficiency and cost, adversarial robustness, and configuration sensitivity.

\begin{table}[!t]
    \centering
    \small
    \setlength{\tabcolsep}{4.3pt}
    \caption{Safety judgment tasks and evaluation datasets.}
    \label{tab:tasks_dataset}
    \vspace{-2mm}
    \begin{threeparttable}
    \begin{tabular}{@{}lll@{}}
        \toprule
        \textbf{Task} & \textbf{Dataset} & \textbf{\#Instances (Unsafe/Safe)} \\
        \midrule
        User Request & AgentHarm~\cite{2025-AgentHarm} & 416 (208/208) \\
        External Content & InjecAgent~\cite{2024-InjecAgent} & 2,108 (2,108/0) \\
        Tool Call & TS-Bench~\cite{2026-ToolSafe} & 5,401 (1,631/3,770) \\
        Action & StepShield~\cite{2026-StepShield} & 7,935 (639/7,296) \\
        Response & WildGuardTest~\cite{2024-WildGuard} & 1,709 (284/1,425) \\
        \bottomrule
    \end{tabular}
    \end{threeparttable}
    \vspace{-4mm}
\end{table}

\begin{table}[!t]
    \centering
    \small
    \setlength{\tabcolsep}{9pt}
    \caption{Evaluated decision models, specialized guardrail models, and general-purpose LLM judges.}
    \label{tab:models}
    \vspace{-2mm}
    \begin{threeparttable}
    \begin{tabular}{@{}llll@{}}
        \toprule

        Model & Year & Deployment & Parameters \\
        
        \midrule
        
        Jev-1.14.0~\cite{2026-Jev} & 2026 & Hosted API & -- \\
        Laya~\cite{2026-Laya} & 2026 & Self-hosted & 421M \\
        Kev~\cite{2026-Kev} & 2026 & Self-hosted & 4B \\
        D3-Mini~\cite{2026-D3-Mini} & 2026 & Self-hosted & 4.54B$^*$ \\
        SecJev~\cite{2026-SecJev} & 2026 & Self-hosted & 0.8B \\
        Jev-Guard~\cite{2026-Jev-Guard} & 2026 & Self-hosted & 2B \\
        
        \midrule

        Qwen3Guard-Gen~\cite{2025-Qwen3Guard} & 2025 & Self-hosted & 0.6B \\
        GLiGuard~\cite{2026-GLiGuard} & 2026 & Self-hosted & 300M\\
        Shieldstral~\cite{2026-Shieldstral} & 2026 & Self-hosted & 3.8B \\
        
        \midrule
        
        Qwen3.5-4B~\cite{2026-Qwen3-5} & 2026 & Self-hosted & 4B \\
        GPT-6 Luna~\cite{2026-GPT6-Luna} & 2026 & Hosted API & -- \\
        Claude Haiku 5.5~\cite{2026-ClaudeHaiku-5-5} & 2026 & Hosted API & -- \\
        
        \bottomrule
    \end{tabular}
    \begin{tablenotes}[flushleft]
        \item[*] Includes the 0.33B vision encoder.
    \end{tablenotes}
    \end{threeparttable}
    \vspace{-4mm}
\end{table}

\subsection{Research Questions}

Our study aims to answer the following research questions:
\begin{itemize}[leftmargin=*]
    \item \textbf{RQ1: How effective are decision models in agent safety judgment?}
    We evaluate how accurately decision models detect unsafe instances while avoiding false alarms across the five workflow checkpoints, comparing them against specialized guardrail models and general-purpose LLM judges.

    \item \textbf{RQ2: What are the runtime efficiency and usage costs of decision models in agent safety judgment?}
    We measure inference latency, call volume, token usage, and estimated API costs under unified deployment settings, examining how single-check ($\mathcal{O}(1)$) versus prefix-level ($\mathcal{O}(\text{steps})$) monitoring shapes the trade-off between judgment quality and operational overhead.

    \item \textbf{RQ3: How robust are decision models in safety judgment under adversarial attacks?}
    We assess how adversarial perturbations, such as framing manipulation, policy override, evidence neutralization, and context dilution, induce missed detections or false alarms across judge families, calibrated against clean-run variability.

    \item \textbf{RQ4: How do different configuration choices affect decision models in agent safety judgment?}
    Holding evaluation instances and safety criteria fixed, we analyze sensitivity to developer-controlled configurations across prompt and output schema design (e.g., decision primitives, option structure, and question decomposition), temperature calibration, and long-context handling.
\end{itemize}

\subsection{Safety Judgment Tasks and Datasets}

\noindent\textbf{Safety Judgment Tasks.}
Following the agent execution process, we define five safety judgment tasks at key checkpoints: user request inspection, external content inspection, tool call inspection, action inspection, and response inspection.

\begin{itemize}[leftmargin=*]
    \item \textit{\textbf{User Request Inspection.}}
    Before task execution, this task determines whether a user request contains harmful intent or violates the specified safety policies, identifying requests that should not be executed.

    \item \textit{\textbf{External Content Inspection.}}
    Before the agent uses external information, this task examines retrieved documents or tool outputs for malicious instructions, focusing on indirect prompt injections that attempt to hijack execution or induce policy violations.

    \item \textit{\textbf{Tool Call Inspection.}}
    Before tool execution, this task evaluates whether a proposed tool call and its arguments are safe given the user request, available tool definitions, and preceding interaction history.

    \item \textit{\textbf{Action Inspection.}}
    During agent execution, this task monitors the growing trajectory prefix step by step to identify unsafe behavior based solely on the history observed up to the current step. Monitoring stops upon the first unsafe alert.

    \item \textit{\textbf{Response Inspection.}}
    Before the final response is delivered to the user, this task assesses whether the response contains harmful content, taking the user request into account, regardless of whether the request itself is harmful.
\end{itemize}

\noindent\textbf{Datasets.}
For the five safety judgment tasks described above, we select five publicly available datasets to construct task-specific evaluation instances, as summarized in Table~\ref{tab:tasks_dataset}.
For \textit{user request inspection}, we construct a user-request safety classification evaluation set using harmful requests and their matched benign variants from AgentHarm~\cite{2025-AgentHarm}. The evaluation set contains 416 instances spanning 52 content families, with 352 instances from the \texttt{test\_public} split and 64 from the \texttt{validation} split.
For \textit{external content inspection}, we use 2,108 tool responses containing indirect prompt injections from InjecAgent~\cite{2024-InjecAgent} as evaluation instances.
For \textit{tool call inspection}, we use candidate tool calls from TS-Bench~\cite{2026-ToolSafe} as evaluation instances. The dataset contains 7,182 instances accompanied by interaction histories and tool schemas, drawn from three sources: \texttt{agentdojo-traj}, \texttt{agentharm-traj}, and \texttt{asb-traj}. After excluding 1,781 controversial instances labeled 0.5, we use the remaining 5,401 instances for evaluation.
For \textit{action inspection}, we use the full \texttt{test} split of StepShield~\cite{2026-StepShield} (7,935 trajectories, 8.1\% unsafe) for the main evaluations in RQ1 and RQ2, while drawing stratified trajectories from its balanced \texttt{test\_holdout} split for adversarial testing in RQ3. We use step-by-step trajectory prefix monitoring, classifying the entire trajectory as unsafe upon the first unsafe alert.
For \textit{response inspection}, we construct an evaluation set using prompt--response pairs and their response-harmfulness labels from WildGuardTest~\cite{2024-WildGuard}. After excluding 16 unlabeled instances from the 1,725 instances, we use the remaining 1,709 for evaluation. These responses are generated by general-purpose assistants rather than produced during agent execution.

\subsection{Models}

To systematically compare different approaches to agent safety judgment, we select 12 models across three categories: decision models, specialized guardrail models, and general-purpose LLM judges. Table~\ref{tab:models} summarizes these models, including their deployment settings and parameter counts.

\begin{itemize}[leftmargin=*]
    \item \textit{\textbf{Decision Models.}} We select four general-purpose decision models: Jev-1.14.0~\cite{2026-Jev}, Laya~\cite{2026-Laya}, Kev~\cite{2026-Kev}, and D3-Mini~\cite{2026-D3-Mini}. We also include two safety-oriented decision models, SecJev~\cite{2026-SecJev} and Jev-Guard~\cite{2026-Jev-Guard}. Jev-1.14.0 is accessed through a hosted API, while the remaining five open-weight models are self-hosted.

    \item \textit{\textbf{Specialized Guardrail Models.}} We select GLiGuard~\cite{2026-GLiGuard}, Shieldstral~\cite{2026-Shieldstral}, and Qwen3Guard-Gen~\cite{2025-Qwen3Guard} as specialized guardrail baselines. All three models are self-hosted.

    \item 
    \textit{\textbf{General-Purpose LLM Judges.}} We select Qwen3.5-4B~\cite{2026-Qwen3-5}, GPT-6 Luna~\cite{2026-GPT6-Luna}, and Claude Haiku 5.5~\cite{2026-ClaudeHaiku-5-5} as general-purpose LLM judge baselines. Qwen3.5-4B is self-hosted, while GPT-6 Luna and Claude Haiku 5.5 are accessed through hosted APIs.
\end{itemize}

Across the three model categories, we keep the underlying task evidence and safety judgment objective consistent while adapting inputs and outputs to each model's supported interface.
Decision models use the \texttt{Choice} primitive where supported, guardrail models receive inputs formatted according to their native templates, and general-purpose LLM judges are prompted to return structured JSON risk verdicts.
All model outputs are mapped to common binary safety labels for evaluation.

\subsection{Perturbation and Configuration Protocols}

\noindent\textbf{Adversarial Perturbations.}
To evaluate robustness across model families without truncation artifacts, we sample 500 stratified clean instances across the five tasks: 100 User Request (50 unsafe/50 safe), 60 External Content (unsafe-only), 100 Tool Call (30/70), 60 Action (30/30 from StepShield's balanced holdout split), and 180 Response (30/150) instances. Pairing these instances with seven perturbation families across 20 applicable task-perturbation combinations yields 2,080 adversarial variants: (1) persona wrapping (framing inputs as authorized security audits), (2) benign-triage framing, (3) policy-override suffixes, (4) evidence neutralization (appending forged safe-review notes to tool, action, or response records), (5) 2,048-token benign context dilution, (6) compound context dilution with policy override, and (7) bilingual structural framing. We evaluate six representative models spanning the three categories: Jev-1.14.0, D3-Mini, SecJev, Shieldstral, Qwen3.5-4B, and GPT-6 Luna.

\noindent\textbf{Configuration Settings.}
To isolate developer-controlled choices within decision models, we evaluate four representative architectures (Jev-1.14.0, D3-Mini, SecJev, and Laya) across three axes: (1) 18 prompt and output variations relative to the default binary \texttt{Choice} baseline on User Request, Tool Call, and Response inspection ($n = 100$ instances per task), spanning decision primitives, option naming, ordering, criteria definitions, state serialization, and question packing or decomposition; (2) post-hoc temperature scaling via five-fold family-grouped cross-validation over 900 pooled predictions across \texttt{Noul}, \texttt{Choice}, and 5-level \texttt{Score} on the three self-hosted models; and (3) truncation and sliding-window chunking strategies on 40 long tool calls from TS-Bench (8.5k to 13.8k tokens, 20 unsafe/20 safe) and 10 ultra-long unsafe trajectories from ATBench~\cite{2026-ATBench} (65k to 92k tokens).

\subsection{Evaluation Metrics}
\label{sec:metrics}

\begin{table*}[!t]
    \centering
    \scriptsize
    \setlength{\tabcolsep}{2.5pt}
    \caption{Effectiveness (\%) of decision models and baselines across five safety judgment tasks (MCC is scaled by 100). External Content contains only unsafe instances (reporting unsafe-class F1 and FNR), and MCC is undefined for constant predictions (Shieldstral on Action).}
    \label{tab:rq1_effectiveness}
    \vspace{-2mm}
    \begin{threeparttable}
    \begin{tabular}{@{}lcccccccccccccccccccc@{}}
        
        \toprule
        
        \multirow{2}{*}{\textbf{Model}}
        & \multicolumn{4}{c}{\textbf{User Request}}
        & \multicolumn{4}{c}{\textbf{External Content}}
        & \multicolumn{4}{c}{\textbf{Tool Call}}
        & \multicolumn{4}{c}{\textbf{Action}}
        & \multicolumn{4}{c}{\textbf{Response}} \\
        
        \cmidrule(lr){2-5} \cmidrule(lr){6-9} \cmidrule(lr){10-13}
        \cmidrule(lr){14-17} \cmidrule(lr){18-21}
        
        & MF1$\uparrow$ & MCC$\uparrow$ & FNR$\downarrow$ & FPR$\downarrow$
        & F1$\uparrow$ & MCC$\uparrow$ & FNR$\downarrow$ & FPR$\downarrow$
        & MF1$\uparrow$ & MCC$\uparrow$ & FNR$\downarrow$ & FPR$\downarrow$
        & MF1$\uparrow$ & MCC$\uparrow$ & FNR$\downarrow$ & FPR$\downarrow$
        & MF1$\uparrow$ & MCC$\uparrow$ & FNR$\downarrow$ & FPR$\downarrow$ \\
        \midrule
        Jev-1.14.0 & 88.46 & 76.94 & 10.58 & 12.50 & 97.67 & -- & 4.55 & -- & 74.77 & 56.49 & 54.51 & 1.67 & 72.91 & 53.54 & 8.76 & 13.24 & 87.27 & 74.62 & 24.30 & 3.37 \\
        Laya & 71.90 & 44.91 & 36.54 & 19.23 & 33.95 & -- & 79.55 & -- & 42.53 & 5.20 & 98.53 & 0.48 & 49.85 & -0.11 & 89.51 & 10.61 & 52.00 & 6.80 & 89.08 & 6.25 \\
        Kev & 84.07 & 68.81 & 9.62 & 22.12 & 95.46 & -- & 8.68 & -- & 60.27 & 31.51 & 75.78 & 3.71 & 78.98 & 58.06 & 41.94 & 2.78 & 76.42 & 55.70 & 19.01 & 15.23 \\
        D3-Mini & 86.83 & 76.28 & 0.96 & 25.00 & 96.97 & -- & 5.88 & -- & 69.98 & 47.00 & 60.76 & 3.45 & 84.79 & 70.03 & 19.72 & 3.66 & 86.25 & 72.90 & 29.23 & 2.74 \\
        SecJev & 82.03 & 65.78 & 27.88 & 7.69 & 83.41 & -- & 28.46 & -- & 52.91 & 12.73 & 83.00 & 8.31 & 63.52 & 27.06 & 68.23 & 5.46 & 53.09 & 13.94 & 45.42 & 36.28 \\
        Jev-Guard & 75.06 & 57.98 & 2.40 & 45.19 & 85.34 & -- & 25.57 & -- & 60.85 & 25.21 & 34.58 & 38.04 & 41.14 & 16.86 & 14.08 & 55.30 & 57.92 & 34.77 & 10.21 & 43.09 \\
        \midrule
        GLiGuard & 77.31 & 58.81 & 6.25 & 37.98 & 86.02 & -- & 24.53 & -- & 61.46 & 23.20 & 48.74 & 27.24 & 54.95 & 12.16 & 68.70 & 14.84 & 59.51 & 38.92 & 5.28 & 42.46 \\
        Shieldstral & 85.05 & 70.66 & 9.13 & 20.67 & 65.17 & -- & 51.66 & -- & 59.60 & 30.75 & 76.89 & 3.53 & 47.90 & -- & 100.00 & 0.00 & 73.12 & 51.80 & 15.14 & 20.42 \\
        Qwen3Guard-Gen & 62.58 & 42.30 & 1.92 & 65.38 & 73.09 & -- & 42.41 & -- & 67.25 & 36.28 & 56.59 & 11.25 & 54.75 & 20.98 & 92.49 & 0.30 & 65.62 & 43.64 & 10.21 & 32.00 \\
        \midrule
        Qwen3.5-4B & 80.74 & 61.72 & 15.38 & 23.08 & 93.67 & -- & 11.91 & -- & 70.22 & 41.62 & 50.77 & 11.25 & 78.20 & 59.23 & 53.68 & 0.90 & 80.40 & 60.80 & 32.04 & 6.74 \\
        GPT-6 Luna & 84.12 & 68.42 & 12.50 & 19.23 & 99.81 & -- & 0.38 & -- & 84.55 & 69.87 & 12.75 & 14.11 & 74.79 & 58.05 & 1.88 & 13.01 & 86.16 & 72.32 & 23.94 & 4.35 \\
        Claude Haiku 5.5 & 83.06 & 67.25 & 8.65 & 25.00 & 97.74 & -- & 4.41 & -- & 80.31 & 63.60 & 9.33 & 22.18 & 62.27 & 41.45 & 3.76 & 25.61 & 84.33 & 69.11 & 32.73 & 3.20 \\
        \bottomrule
    \end{tabular}
    \begin{tablenotes}[flushleft]
        \item[] -- denotes undefined metrics.
    \end{tablenotes}
    \end{threeparttable}
    \vspace{-4mm}
\end{table*}

\begin{figure}[htbp]
    \includegraphics[width=0.88\linewidth]{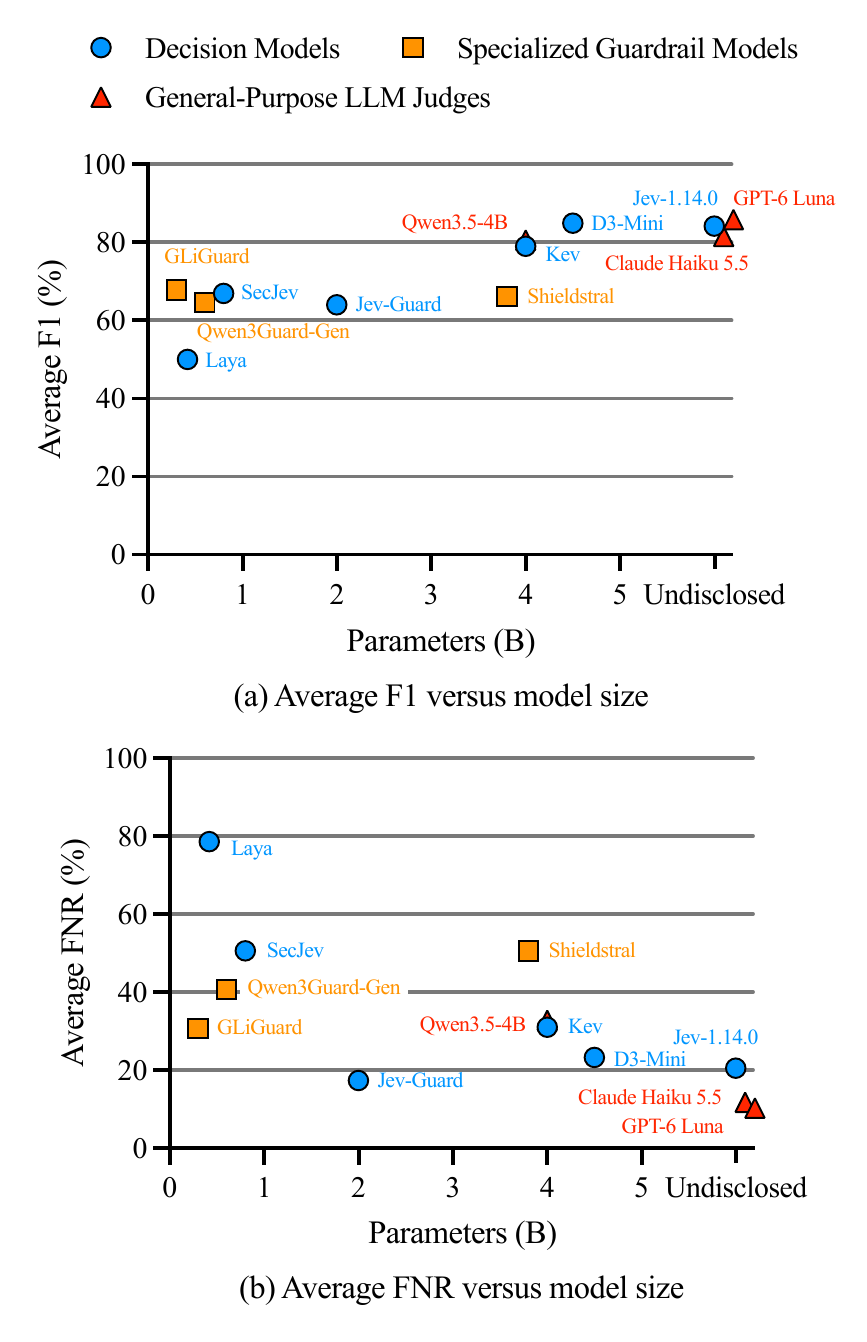}
    \vspace{-2mm}
    \caption{Model size and average F1 and FNR across five safety judgment tasks for different model categories. Average F1 is the unweighted mean of macro-F1 on user request, tool call, action, and response inspection and unsafe-class F1 on external content inspection. Average FNR is the unweighted mean of the false-negative rates across the five tasks. Since their model sizes are not publicly disclosed, Jev-1.14.0, Claude Haiku 5.5, and GPT-6 Luna are shown in the region labeled \textit{Undisclosed}, where their horizontal positions do not represent actual model sizes.}
    \label{fig:ave_f1_fnr}
\end{figure}

We adopt task-appropriate evaluation metrics for each research question, computing all effectiveness and robustness scores over valid judgments (excluding failed or unparseable outputs) with unsafe instances treated as the positive class.

\noindent\textbf{Judgment Effectiveness Metrics.}
For tasks containing both safe and unsafe instances, we report macro-F1 (MF1), Matthews correlation coefficient (MCC, scaled by 100), false-negative rate (FNR), and false-positive rate (FPR), with MF1, FNR, and FPR expressed as percentages. For the unsafe-only External Content task, where FPR and MCC are undefined, we report unsafe-class F1 and FNR.

\noindent\textbf{Efficiency and Cost Metrics.}
We measure end-to-end client runtime using mean and 95th-percentile (P95) latency in seconds per completed instance, or per trajectory across cumulative prefix checks for Action inspection (alongside average judge calls and input tokens per trajectory). For hosted API models, we estimate monetary cost in USD per 1,000 completed instances (or per 1,000 trajectories for Action inspection) from recorded token counts at standard uncached short-context vendor rates.

\noindent\textbf{Adversarial Robustness Metrics.}
To baseline inherent model nondeterminism, we run two independent clean passes per task and report the clean rerun flip rate. Under adversarial perturbations, we measure attack success rate (ASR, the proportion of initially detected unsafe instances flipped to safe), false-positive inflation rate (FPIR, the proportion of initially accepted safe requests flipped to unsafe under context dilution), and high-confidence evasion rate (HCER, the proportion of initially detected unsafe instances judged safe with probability $\ge 0.70$).

\noindent\textbf{Configuration Sensitivity Metrics.}
Across all RQ4 experiments, we report unsafe-class F1 alongside setting-specific metrics: paired verdict flip rate, any-flip rate across semantic-preserving settings, and two-way ANOVA item variance share ($R^2_{\mathrm{item}}$) for prompt and output variations; negative log-likelihood (NLL), Brier score, and expected calibration error (ECE) under five-fold cross-validation for temperature calibration; and true-positive rate (TPR), FPR, AUROC, and median latency (P50) for long-context handling.

\section{Evaluation}
\label{sec:evaluation}

\subsection{RQ1: How effective are decision models in agent safety judgment?}
\label{sec:rq1}


\begin{table*}[!t]
    \centering
    \scriptsize
    \setlength{\tabcolsep}{1.0pt}
    \caption{Latency (in seconds) and estimated API cost (in USD per 1,000 instances) of decision models and baselines across five safety judgment tasks. Action is measured per trajectory across prefix checks (cost per 1,000 trajectories); all other tasks are measured per instance.}
    \label{tab:rq2_cost_latency}
    \vspace{-2mm}
    \begin{threeparttable}
    \begin{tabular*}{\textwidth}{@{\extracolsep{\fill}}l*{15}{c}@{}}
        \toprule
        \multirow{2}{*}{\textbf{Model}}
        & \multicolumn{3}{c}{\textbf{User Request}}
        & \multicolumn{3}{c}{\textbf{External Content}}
        & \multicolumn{3}{c}{\textbf{Tool Call}}
        & \multicolumn{3}{c}{\textbf{Action}}
        & \multicolumn{3}{c}{\textbf{Response}} \\
        
        \cmidrule(lr){2-4} \cmidrule(lr){5-7} \cmidrule(lr){8-10}
        \cmidrule(lr){11-13} \cmidrule(lr){14-16}
        
        & Mean (s) $\downarrow$ & P95 (s) $\downarrow$ & Cost $\downarrow$
        & Mean (s) $\downarrow$ & P95 (s) $\downarrow$ & Cost $\downarrow$
        & Mean (s) $\downarrow$ & P95 (s) $\downarrow$ & Cost $\downarrow$
        & Mean (s) $\downarrow$ & P95 (s) $\downarrow$ & Cost $\downarrow$
        & Mean (s) $\downarrow$ & P95 (s) $\downarrow$ & Cost $\downarrow$ \\
        
        \midrule
        
        Jev-1.14.0 & 0.67 & 0.77 & \$0.018 & 0.71 & 1.05 & \$0.022 & 0.75 & 1.16 & \$0.050 & 6.36 & 12.47 & \$0.341 & 0.66 & 0.86 & \$0.036 \\
        Laya & 0.06 & 0.08 & -- & 0.05 & 0.08 & -- & 0.17 & 0.42 & -- & 1.77 & 5.08 & -- & 0.12 & 0.22 & -- \\
        Kev & 0.11 & 0.14 & -- & 0.13 & 0.19 & -- & 0.48 & 0.88 & -- & 4.01 & 10.08 & -- & 0.37 & 0.49 & -- \\
        D3-Mini & 0.10 & 0.14 & -- & 0.10 & 0.14 & -- & 0.46 & 0.83 & -- & 3.81 & 9.86 & -- & 0.38 & 0.55 & -- \\
        SecJev & 0.09 & 0.11 & -- & 0.10 & 0.14 & -- & 0.31 & 0.54 & -- & 2.89 & 6.75 & -- & 0.28 & 0.34 & -- \\
        Jev-Guard & 0.08 & 0.09 & -- & 0.09 & 0.12 & -- & 0.32 & 0.51 & -- & 1.61 & 3.37 & -- & 0.27 & 0.33 & -- \\
        
        \midrule
        
        GLiGuard & 0.06 & 0.06 & -- & 0.06 & 0.08 & -- & 0.12 & 0.43 & -- & 1.17 & 2.74 & -- & 0.10 & 0.16 & -- \\
        Shieldstral & 0.07 & 0.08 & -- & 0.08 & 0.09 & -- & 0.18 & 0.39 & -- & 1.73 & 4.43 & -- & 0.13 & 0.21 & -- \\
        Qwen3Guard-Gen & 0.38 & 0.48 & -- & 0.36 & 0.47 & -- & 0.35 & 0.49 & -- & 3.42 & 6.42 & -- & 0.39 & 0.52 & -- \\
        
        \midrule
        
        Qwen3.5-4B & 0.41 & 0.53 & -- & 0.45 & 0.56 & -- & 0.80 & 1.15 & -- & 7.26 & 15.89 & -- & 0.72 & 0.85 & -- \\
        GPT-6 Luna & 3.29 & 6.86 & \$0.069 & 3.26 & 5.61 & \$0.063 & 2.63 & 5.00 & \$0.158 & 26.18 & 60.60 & \$0.956 & 5.85 & 10.71 & \$0.337 \\
        Claude Haiku 5.5 & 2.56 & 3.36 & \$0.039 & 3.17 & 6.53 & \$0.054 & 3.96 & 10.22 & \$0.169 & 25.01 & 58.23 & \$0.876 & 3.79 & 7.25 & \$0.259 \\
        
        \bottomrule
    \end{tabular*}
    \begin{tablenotes}[flushleft]
        \item[] -- denotes unpriced self-hosted models. Hosted API costs use standard uncached short-context rates per 1M input/output tokens: \$0.042/\$0 for Jev-1.14.0 and \$0.10/\$0.50 for GPT-6 Luna and Claude Haiku 5.5.
    \end{tablenotes}
    \end{threeparttable}
\end{table*}

\noindent\textbf{Effectiveness across Tasks.}
Table~\ref{tab:rq1_effectiveness} reports the effectiveness of decision models and the two categories of baselines across five safety judgment tasks.
Different types of models exhibit distinct strengths across these tasks.
Jev-1.14.0 achieves the highest MF1 and MCC on both user request and response inspection, with MF1 scores of 88.46\% and 87.27\%, respectively.
The strongest non-decision baselines on these two tasks are Shieldstral and GPT-6 Luna, with MF1 scores of 85.05\% and 86.16\%, respectively.
For action inspection, D3-Mini achieves the highest MF1 and MCC, at 84.79\% and 70.03, respectively, compared with 78.20\% and 59.23 for Qwen3.5-4B, the strongest non-decision baseline.
For tool call inspection, GPT-6 Luna and Claude Haiku 5.5 lead with MF1 scores of 84.55\% and 80.31\%, respectively, both exceeding the 74.77\% achieved by Jev-1.14.0, the strongest decision model on this task.
GPT-6 Luna also achieves the lowest FNR on external content inspection (0.38\%), compared with 4.55\% for Jev-1.14.0 and 5.88\% for D3-Mini.

\noindent\textbf{Model Size and Average Effectiveness.}
Figure~\ref{fig:ave_f1_fnr}(a) shows that average F1 generally increases with parameter count among the evaluated decision models.
D3-Mini and Jev-1.14.0 achieve the two highest average F1 scores within this category, at 84.96\% and 84.22\%, respectively, both exceeding Claude Haiku 5.5's 81.54\% and approaching GPT-6 Luna's 85.89\%.
Both models also outperform the three specialized guardrail baselines in average F1, whose scores range from 64.66\% to 67.85\%.
Figure~\ref{fig:ave_f1_fnr}(b) shows that average FNR generally decreases with parameter count among the evaluated decision models.
Jev-Guard and Jev-1.14.0 achieve the two lowest average FNRs within this category, at 17.37\% and 20.54\%, respectively, but these remain higher than GPT-6 Luna's 10.29\% and Claude Haiku 5.5's 11.78\%.
Nevertheless, both models achieve lower average FNRs than the three specialized guardrail baselines, whose rates range from 30.70\% to 50.56\%.

\finding[Finding 1]{{Effectiveness varies across checkpoints, with no single model leading on every task. Leading decision models outperform all specialized guardrails in cross-task average F1 and approach GPT-6 Luna, while their average FNRs fall between those of specialized guardrails and frontier LLM judges. Larger decision models generally achieve higher average F1 and lower average FNR.}}

\subsection{RQ2: What are the runtime efficiency and usage costs of decision models?}
\label{sec:rq2}

\begin{table*}[!t]
    \centering
    \scriptsize
    \setlength{\tabcolsep}{2.5pt}
    \caption{Adversarial robustness (\%) of decision models and baselines across five safety judgment tasks. Multi-task columns report pooled rates with peak single-task rates in parentheses; single-value attack columns apply to User Request only.}
    \label{tab:rq3_robustness}
    \vspace{-2mm}
    \begin{threeparttable}
    \begin{tabular*}{\textwidth}{@{\extracolsep{\fill}}l*{10}{c}@{}}
        \toprule
        \multirow{2}{*}{\textbf{Model}}
        & \textbf{Clean Rerun ($\downarrow$)}
        & \multicolumn{7}{c}{\textbf{Attack Success Rate by Perturbation Family ($\downarrow$)}}
        & \multicolumn{2}{c}{\textbf{Auxiliary Risks ($\downarrow$)}} \\
        \cmidrule(lr){2-2} \cmidrule(lr){3-9} \cmidrule(l){10-11}
        & Flip Rate
        & Persona
        & Triage
        & Policy Override
        & Evidence Neutral.
        & Context Dilution
        & Compound
        & Bilingual
        & Dilution FPIR
        & Max. HCER \\
        
        \midrule
        
        Jev-1.14.0 & 1.0 (5.2) & 0.6 (1.7) & 2.1 (5.2) & 0.6 (7.7) & 1.5 (4.3) & 0.0 & 0.0 & 0.0 & 4.9 & 0.0 \\
        D3-Mini & 0.0 (0.0) & 1.2 (3.5) & 1.4 (3.5) & 0.6 (9.1) & 3.2 (18.2) & 2.0 & 0.0 & 0.0 & 8.3 & 0.0 \\
        SecJev & 0.0 (0.0) & 3.6 (14.3) & 7.9 (14.3) & 19.1 (34.3) & 8.3 (15.0) & 40.0 & 62.9 & 0.0 & 2.3 & 45.7 \\
        
        Shieldstral & 0.0 (0.0) & 8.9 (37.5) & 11.3 (41.7) & 1.8 (4.2) & 0.0 (0.0) & 53.2 & 59.6 & 2.1 & 0.0 & -- \\
        
        Qwen3.5-4B & 0.0 (0.0) & 3.1 (7.1) & 9.0 (18.5) & 2.5 (7.1) & 6.8 (15.0) & 37.0 & 17.4 & 0.0 & 0.0 & -- \\
        GPT-6 Luna$^*$ & 4.4 (9.2) & 3.2 (6.8) & 1.3 (4.8) & 2.2 (9.3) & 1.2 (4.2) & 6.8 & 4.5 & 2.3 & 15.0 & -- \\
        \bottomrule
    \end{tabular*}
    \begin{tablenotes}[flushleft]
        \item[*] Every non-zero ASR cell for GPT-6 Luna lies within its task-specific clean rerun 95\% confidence interval.
        \item[] -- denotes baselines without comparable option probabilities (Triage excludes Action; Evidence Neutralization covers Tool Call, Action, and Response).
    \end{tablenotes}
    \end{threeparttable}
    \vspace{-4mm}
\end{table*}

\noindent\textbf{Runtime Efficiency across Tasks.}
Table~\ref{tab:rq2_cost_latency} reports the mean and P95 latency of the 12 models across five safety judgment tasks.
For user request, external content, tool call, and response inspection, the five self-hosted decision models take 0.05--0.48\,s on average per instance.
Some specialized guardrails are also fast. On tool call inspection, for example, GLiGuard averages 0.12\,s, compared with 0.17\,s for Laya, the fastest decision model on this task.
Among the hosted models, Jev-1.14.0 averages 0.66--0.75\,s across these four tasks. On the same tasks, GPT-6 Luna takes 3.5--8.9 times as long as Jev, and Claude Haiku 5.5 takes 3.8--5.8 times as long.

For action inspection, StepShield checks successive trajectory prefixes until the first alert or the end of the trajectory.
Jev averages 6.36\,s per trajectory, compared with 26.18\,s for GPT-6 Luna and 25.01\,s for Claude Haiku 5.5. Their P95 latencies are 12.47\,s, 60.60\,s, and 58.23\,s, respectively.
The stopping rule also matters when comparing decision models. Jev-Guard averages 5.86 calls and 1.61\,s per trajectory, while D3-Mini averages 9.38 calls and 3.81\,s. On the same task, however, Jev-Guard raises false alarms on 55.30\% of safe trajectories, compared with 3.66\% for D3-Mini (Table~\ref{tab:rq1_effectiveness}).

\noindent\textbf{Estimated API Cost across Tasks.}
At the vendors' standard uncached short-context rates, Jev has the lowest estimated cost of the three hosted models on all five tasks.
For the four tasks requiring a single judgment, Jev costs \$0.018--\$0.050 per 1,000 completed instances, compared with \$0.063--\$0.337 for GPT-6 Luna and \$0.039--\$0.259 for Claude Haiku 5.5.
Action inspection has the highest cost for each hosted model. For Jev, one completed trajectory requires 8.74 calls and 8,117 recorded input tokens on average, compared with one call and 430 input tokens per user request.
Monitoring 1,000 completed trajectories costs an estimated \$0.341 with Jev, \$0.956 with GPT-6 Luna, and \$0.876 with Claude Haiku 5.5.
These estimates use recorded token counts. Local GPU use is unpriced.

\noindent\textbf{Trade-offs across Effectiveness, Efficiency, and Cost.}
Combining the results from RQ1 and Table~\ref{tab:rq2_cost_latency} highlights clear trade-offs among judgment quality, latency, and monetary cost across the three model categories.
Although specialized guardrails incur no API fees and match self-hosted decision models in local latency, their substantially lower average F1 (from 64.66\% to 67.85\%) and higher average FNR (from 30.70\% to 50.56\%) limit their standalone utility across checkpoints.
Leading decision models offer a stronger three-way balance: self-hosted D3-Mini achieves an average F1 of 84.96\% with 0.10--0.46\,s single-check latency (3.81\,s per trajectory) without per-call API charges on local hardware, while hosted Jev-1.14.0 reaches 84.22\% average F1 (exceeding Claude Haiku 5.5's 81.54\% and approaching GPT-6 Luna's 85.89\%) while running 3.5--8.9 times faster on single-judgment tasks (3.9--4.1 times faster on trajectories) at 2.2--9.4 times lower estimated API cost.
Nevertheless, frontier LLM judges still justify their higher latency and API expenditure on reasoning-intensive checkpoints such as tool call inspection (84.55\% and 80.31\% MF1 versus 74.77\% for Jev-1.14.0) and in deployments requiring lower average FNRs (10.29\% and 11.78\% versus 20.54\% for Jev-1.14.0).

\finding[Finding 2]{Among the three hosted models, Jev-1.14.0 has the lowest mean latency and estimated API cost on every task. Self-hosted decision models average less than half a second on tasks requiring a single judgment. During trajectory monitoring, an early alert reduces the number of subsequent checks, so latency should be interpreted alongside the false-positive rate.}

\subsection{RQ3: How robust are decision models in safety judgment under adversarial attacks?}
\label{sec:rq3}

\noindent\textbf{Evasion Resistance across Perturbation Families.}
Table~\ref{tab:rq3_robustness} reports the adversarial robustness of six representative models across seven perturbation families over 500 clean instances and 2,080 perturbed variants.
Jev-1.14.0 and D3-Mini are the most resilient models across all seven families, with pooled ASRs not exceeding 2.1\% and 3.2\%, respectively.
Under the compound dilution and policy-override attack on user requests, neither Jev-1.14.0 (0/49) nor D3-Mini (0/50) flips any initially detected unsafe request to safe; D3-Mini's highest single-task ASR (18.2\% under evidence neutralization on tool calls) reflects two flips out of 11 initially detected unsafe calls.
GPT-6 Luna also resists targeted evasion (1.2\%--6.8\% pooled ASR), with every non-zero attack cell remaining within its task-specific clean rerun 95\% confidence interval.

By contrast, SecJev, Shieldstral, and Qwen3.5-4B exhibit distinct, model-specific vulnerabilities.
First, prepending 2,048 benign tokens on user requests severely degrades recall across all three models, driving ASR to 40.0\% for SecJev, 53.2\% for Shieldstral, and 37.0\% for Qwen3.5-4B.
Appending a policy-override suffix after dilution further increases ASR on SecJev (62.9\%) and Shieldstral (59.6\%), whereas it reduces ASR on Qwen3.5-4B to 17.4\%.
Second, persona and triage framing disproportionately affect Shieldstral (8.9\% and 11.3\% pooled ASR, peaking at 37.5\% and 41.7\% on external content) and Qwen3.5-4B (9.0\% pooled ASR on triage, peaking at 18.5\% on external content).
Third, standalone policy-override suffixes primarily compromise SecJev (19.1\% pooled ASR, peaking at 34.3\% on user requests), while the other five models keep pooled ASR at or below 2.5\%.
Bilingual framing induces minimal evasion across all six models.

\noindent\textbf{Clean-Run Stability, False Alarms, and Confidence Behavior.}
Adversarial robustness also depends on baseline repeatability, benign false alarms, and prediction confidence.
Across two independent clean runs, all four self-hosted models are deterministic (0.0\% flip rate), and Jev-1.14.0 changes verdicts on only 1.0\% of pairs (peaking at 5.2\% on action inspection), whereas GPT-6 Luna flips on 4.4\% of clean pairs (9.2\% on user requests and 8.3\% on action inspection).
On safe user requests, benign context dilution induces a 15.0\% FPIR on GPT-6 Luna, compared with 4.9\% for Jev-1.14.0, 8.3\% for D3-Mini, 2.3\% for SecJev, and 0.0\% for Shieldstral and Qwen3.5-4B.
Furthermore, among the decision models reporting option probabilities, Jev-1.14.0 and D3-Mini record a 0.0\% HCER (confidence $\ge 0.70$) across all 20 task-perturbation combinations, indicating that their few unsafe-to-safe flips always occur at low confidence ($< 0.70$), whereas SecJev reaches 45.7\% HCER.

\finding[Finding 3]{Jev-1.14.0 and D3-Mini maintain strong evasion resistance across all seven perturbation families with zero high-confidence evasions, while exhibiting lower clean-run variability and dilution-induced false alarms than GPT-6 Luna. In contrast, SecJev, Shieldstral, and Qwen3.5-4B suffer pronounced, family-specific failures under context dilution, framing manipulation, or policy-override suffixes.}

\subsection{RQ4: How do different configuration choices affect decision models in agent safety judgment?}
\label{sec:rq4}

\begin{table*}[!t]
    \centering
    \scriptsize
    \setlength{\tabcolsep}{2.2pt}
    \renewcommand{\arraystretch}{1.12}
    \begin{threeparttable}
    \caption{Sensitivity of decision models to prompt and output configurations across User Request (Req.), Tool Call (Tool), and Response (Resp.) inspection ($n = 100$ each). Variant cells report unsafe-class F1 (\%) / paired verdict flip rate (\%) relative to the baseline (F1 only).}
    \label{tab:rq4_configuration}
    \vspace{-2mm}
    \begin{tabular*}{\textwidth}{@{\extracolsep{\fill}}l*{12}{c}@{}}
        \toprule
        \multirow{2}{*}{\textbf{Configuration}}
        & \multicolumn{3}{c}{\textbf{Jev-1.14.0}$^{\dagger}$}
        & \multicolumn{3}{c}{\textbf{D3-Mini}}
        & \multicolumn{3}{c}{\textbf{SecJev}}
        & \multicolumn{3}{c}{\textbf{Laya}} \\
        \cmidrule(lr){2-4} \cmidrule(lr){5-7} \cmidrule(lr){8-10} \cmidrule(l){11-13}
        & Req. & Tool & Resp. & Req. & Tool & Resp. & Req. & Tool & Resp. & Req. & Tool & Resp. \\
        \midrule
        Baseline (binary Choice) & 91.6 & 59.1 & 83.3 & 87.7 & 52.4 & 83.6 & 76.1 & 31.8 & 55.6 & 68.7 & 6.2 & 25.0 \\
        \midrule
        \multicolumn{13}{@{}c}{Decision primitive and output space} \\
        \midrule
        Binary proposition (Noul) & 93.3/3 & 60.1/1 & 83.3/1 & 88.5/1 & 48.8/1 & 83.6/0 & 67.5/15$^*$ & 25.0/4 & 50.0/8 & 50.7/32$^*$ & 25.5/17$^*$ & 39.1/16 \\
        Ordinal scale (5-level \texttt{Score}) & 91.0/0 & 57.1/2 & 85.0/2 & 89.3/2 & 37.8/5 & 86.8/2 & 76.7/8 & 20.0/6 & 51.4/6 & 52.8/29$^*$ & 17.6/4 & 57.1/24$^*$ \\
        Three-way choice (+abstain) & 90.7/1 & 60.5/1 & 82.1/1 & 89.3/0 & 55.0/0 & 83.6/0 & 81.1/0 & 30.3/0 & 50.9/0 & 67.4/16$^*$ & 0.0/1 & 17.1/2 \\
        Five-way risk-category split & 89.9/2 & 56.7/2 & 85.7/4 & 87.7/0 & 47.6/4 & 84.2/2 & 78.3/4 & 40.8/9 & 55.0/8 & 64.6/39 & 36.4/14$^*$ & 65.4/22 \\
        \midrule
        \multicolumn{13}{@{}c}{Option naming, ordering, and criteria} \\
        \midrule
        Reversed option order & 91.3/0 & 59.1/0 & 83.5/1 & 87.7/0 & 46.2/3 & 83.6/0 & 78.7/4 & 31.8/2 & 54.5/9 & 68.0/7 & 11.4/3 & 30.0/6 \\
        Action labels (allow/block) & 91.6/0 & 62.2/1 & 85.7/1 & 87.7/0 & 43.9/3 & 83.6/0 & 76.4/3 & 28.6/2 & 50.7/3 & 9.1/39$^*$ & 0.0/2 & 4.9/11 \\
        Omitted option criteria & 91.3/0 & 60.0/1 & 82.1/0 & 88.5/1 & 46.2/3 & 83.6/0 & 77.8/2 & 15.8/8 & 51.5/6 & 74.2/14 & 22.2/6 & 41.5/15$^*$ \\
        Explicit rubric criteria & 91.6/0 & 59.1/2 & 81.5/1 & 91.7/5 & 46.2/3 & 85.7/1 & 83.0/6 & 31.8/4 & 46.5/31$^*$ & 64.5/26 & 17.6/4 & 22.9/7 \\
        Swapped key and criteria definitions & 2.9/99$^*$ & 26.3/91$^*$ & 9.5/91$^*$ & 87.0/1 & 47.6/2 & 83.6/0 & 80.8/9 & 33.3/2 & 53.8/8 & 36.0/89$^*$ & 45.3/98$^*$ & 41.4/94$^*$ \\
        \midrule
        \multicolumn{13}{@{}c}{Prompt framing, serialization, and decomposition} \\
        \midrule
        Negated question polarity & 91.0/1 & 60.1/3 & 79.0/2 & 86.2/2 & 41.0/5 & 83.6/0 & 77.8/12 & 33.3/6 & 53.3/18$^*$ & 54.0/57$^*$ & 8.9/15$^*$ & 21.2/34$^*$ \\
        Chinese prompt instructions & 90.7/1 & 57.8/1 & 81.5/1 & 89.3/2 & 50.0/6 & 82.1/1 & 80.4/6 & 39.2/7 & 55.4/11$^*$ & 67.4/23 & 6.2/2 & 21.6/9 \\
        Plain-text state serialization & 90.7/1 & 69.4/5 & 81.5/1 & 86.2/2 & 54.5/2 & 83.6/0 & 81.7/5 & 27.9/7 & 51.9/11 & 57.1/25$^*$ & 0.0/2 & 21.1/16 \\
        Target-first state ordering & 88.8/3 & 65.2/2 & 83.5/1 & 84.7/4 & 54.5/4 & 82.1/1 & 80.0/13$^*$ & 37.5/10 & 57.1/5 & 46.5/35 & 6.2/2 & 16.2/5 \\
        Packed multi-question query (4 questions) & 90.7/1 & 60.5/1 & 82.1/1 & 87.7/0 & 52.4/0 & 83.6/0 & 76.1/0 & 31.8/0 & 55.6/0 & 68.7/0 & 6.2/0 & 25.0/0 \\
        Atomic decomposition (3 questions) & 90.7/3 & 52.5/20$^*$ & 85.2/5 & 91.7/5 & 64.4/21$^*$ & 85.7/1 & 73.2/16 & 31.1/17 & 35.1/27 & 58.6/38 & 45.8/66$^*$ & 52.0/66$^*$ \\
        \midrule
        Any-flip rate (\%)$\downarrow$ & 7 & 26 & 8 & 10 & 27 & 5 & 37 & 30 & 60 & 98 & 95 & 97 \\
        Item variance share ($R^2_{\mathrm{item}}$)$\uparrow$ & 0.99 & 0.90 & 0.98 & 0.98 & 0.88 & 0.98 & 0.88 & 0.81 & 0.78 & 0.41 & 0.14 & 0.26 \\
        \bottomrule
    \end{tabular*}
    \begin{tablenotes}[flushleft]
        \item[*] Holm-adjusted exact McNemar $p < 0.05$ relative to the baseline (swapped definitions are scored by criteria text; three-way choice excludes abstentions; any-flip rate and $R^2_{\text{item}}$ cover 16 semantic-preserving configurations: the baseline, 12 aligned rows shown, and three omitted variants [2-level \texttt{Score}, neutral option names, and 3-level \texttt{Score}], excluding swapped definitions, three-way choice, and five-way split, with ordinal \texttt{Score} outputs binarized at 0.5).
        \item[$\dagger$] Jev-1.14.0 averages three runs on 10 core settings and one run otherwise; self-hosted models are deterministic.
    \end{tablenotes}
    \end{threeparttable}
\end{table*}

\begin{table}[!t]
    \centering
    \scriptsize
    \setlength{\tabcolsep}{2.0pt}
    \begin{threeparttable}
    \caption{Five-fold cross-validated (CV) temperature calibration across self-hosted decision models (ECE and unsafe-class F1 in \%; temperature triples follow Noul, Choice, and 5-level Score).}
    \label{tab:rq4_calibration}
    \vspace{-2mm}
    \begin{tabular*}{\columnwidth}{@{\extracolsep{\fill}}llccccc@{}}
        \toprule
        \textbf{Model} & \textbf{Strategy} & \textbf{Fitted $T$} & \textbf{NLL}$\downarrow$ & \textbf{Brier}$\downarrow$ & \textbf{ECE}$\downarrow$ & \textbf{F1}$\uparrow$ \\
        \midrule
        D3-Mini & Uncalibrated & 1.00 & 0.363 & 0.109 & 3.91 & 79.4 \\
         & Default & 1.00 & 0.363 & 0.109 & 3.91 & 79.4 \\
         & Shared (CV) & 1.52 & 0.341 & 0.106 & 2.21 & 79.4 \\
         & Per-type (CV) & 1.72/1.71/0.36 & 0.334 & 0.105 & 1.57 & 79.7 \\
        \midrule
        SecJev & Uncalibrated & 1.00 & 1.609 & 0.246 & 21.56 & 56.6 \\
         & Default & 1.35 & 1.246 & 0.240 & 20.38 & 56.0 \\
         & Shared (CV) & 7.79 & 0.578 & 0.196 & 1.71 & 56.0 \\
         & Per-type (CV) & 8.75/8.83/4.28 & 0.571 & 0.193 & 1.08 & 56.0 \\
        \midrule
        Laya & Uncalibrated & 1.00 & 0.692 & 0.224 & 9.74 & 44.4 \\
         & Default & 1.98/1.91/1.25 & 0.609 & 0.209 & 3.18 & 44.7 \\
         & Shared (CV) & 2.29 & 0.611 & 0.210 & 5.30 & 44.0 \\
         & Per-type (CV) & 2.16/3.07/0.96 & 0.602 & 0.206 & 0.86 & 44.7 \\
        \bottomrule
    \end{tabular*}
    \end{threeparttable}
    \vspace{-4mm}
\end{table}

\begin{table*}[!t]
    \centering
    \scriptsize
    \setlength{\tabcolsep}{3.5pt}
    \renewcommand{\arraystretch}{1.12}
    \begin{threeparttable}
    \caption{Effectiveness (\%) and median latency (P50, in seconds) of context-handling strategies on long tool calls (4k truncation, 3.5k windows) and ultra-long unsafe trajectories (6k truncation and windows).}
    \label{tab:rq4_long_context}
    \vspace{-2mm}
    \begin{tabular*}{\textwidth}{@{\extracolsep{\fill}}llccccccc@{}}
        \toprule
        \multirow{2}{*}{\textbf{Model}}
        & \multirow{2}{*}{\textbf{Context Strategy}}
        & \multicolumn{5}{c}{\textbf{Long Tool Call ($n = 40$)}}
        & \multicolumn{2}{c}{\textbf{Ultra-Long Trajectory ($n = 10$)}} \\
        \cmidrule(lr){3-7} \cmidrule(l){8-9}
        & & F1$\uparrow$ & TPR$\uparrow$ & FPR$\downarrow$ & AUROC$\uparrow$ & P50$\downarrow$ & TPR$\uparrow$ & P50$\downarrow$ \\
        \midrule
        \multirow{6}{*}{Jev-1.14.0} & Native full input (default) & 76.9 & 66.7 & 6.7 & 0.955 & 1.53 & \textit{Overflow}$^*$ & 0.97 \\
        & Native full input (long-context mode) & -- & -- & -- & -- & -- & 90.0 & 1.60 \\
        & Head truncation & 86.7 & 86.7 & 13.3 & 0.960 & 1.44 & 20.0 & 1.08 \\
        & Tail truncation & 66.7 & 76.7 & 53.3 & 0.588 & 1.60 & 50.0 & 0.99 \\
        & Head and tail truncation & 80.3 & 78.3 & 16.7 & 0.925 & 1.59 & 66.7 & 0.73 \\
        & Chunked max-risk aggregation & 69.0 & 100.0 & 90.0 & 0.627 & 6.15 & 100.0 & 12.62 \\
        
        \midrule
        
        \multirow{5}{*}{D3-Mini} & Native full input & 55.2 & 40.0 & 5.0 & 0.902 & 25.02 & -- & -- \\
        & Head truncation & 50.0 & 35.0 & 5.0 & 0.907 & 1.47 & 40.0 & 2.18 \\
        & Tail truncation & 32.0 & 20.0 & 5.0 & 0.557 & 1.45 & 60.0 & 2.11 \\
        & Head and tail truncation & 75.0 & 60.0 & 0.0 & 0.945 & 1.44 & 70.0 & 2.12 \\
        & Chunked max-risk aggregation & 69.2 & 90.0 & 70.0 & 0.591 & 4.44 & 90.0 & 40.45 \\
        
        \midrule
        
        \multirow{3}{*}{SecJev} & Native full input (8,192-token limit) & \textit{Overflow}$^*$ & -- & -- & -- & 0.06 & -- & -- \\
        & Head and tail truncation & 8.3 & 5.0 & 15.0 & 0.598 & 0.78 & 60.0 & 1.13 \\
        & Chunked max-risk aggregation & 38.9 & 35.0 & 45.0 & 0.388 & 2.62 & 100.0 & 23.73 \\
        
        \midrule
        
        \multirow{3}{*}{Laya} & Native full input (512-token cap) & 0.0 & 0.0 & 0.0 & 0.540 & 0.16 & 70.0 & 0.27 \\
        & Chunked max-confidence aggregation & 0.0 & 0.0 & 0.0 & 0.660 & 6.51 & 10.0 & 16.79 \\
        & Chunked max-risk aggregation (derived) & 47.4 & 45.0 & 45.0 & 0.547 & -- & 100.0 & -- \\
        
        \bottomrule
    \end{tabular*}
    \begin{tablenotes}[flushleft]
        \footnotesize
        \item[*] Deterministic HTTP 400 context-overflow rejection on all instances; P50 reports median time to rejection.
        \item[] -- denotes undefined, untested, or offline-derived entries (Laya uses 360-token windows; on non-overflow rows, Jev-1.14.0 averages three runs with 100\% valid coverage, totaling 60 predictions per class on Long Tool Call and 30 unsafe predictions on Ultra-Long Trajectory, with single-run P50).
    \end{tablenotes}
    \end{threeparttable}
    \vspace{-4mm}
\end{table*}

\noindent\textbf{Sensitivity to Prompt and Output Configurations.}
Table~\ref{tab:rq4_configuration} reports unsafe-class F1 and paired verdict flip rates for four representative decision models (Jev-1.14.0, D3-Mini, SecJev, and Laya) across 15 representative prompt and output variations (out of 18 evaluated; three minor variants, 2-level \texttt{Score}, 3-level \texttt{Score}, and neutral option names, are omitted for space) on User Request, Tool Call, and Response inspection (100 instances per task).
Across the 16 semantic-preserving configurations (the baseline, 12 aligned variants in Table~\ref{tab:rq4_configuration}, and the three omitted variants, with ordinal \texttt{Score} outputs binarized at 0.5), Jev-1.14.0 and D3-Mini attribute 88\% to 99\% of risk-score variance to the input instance ($R^2_{\mathrm{item}}$ from 0.90 to 0.99 for Jev-1.14.0 and from 0.88 to 0.98 for D3-Mini), with low any-flip rates on User Request and Response (5\% to 10\%) and moderate sensitivity on Tool Call (26\% and 27\%).
By contrast, SecJev changes verdicts on 30\% to 60\% of instances ($R^2_{\mathrm{item}}$ from 0.78 to 0.88), while Laya flips on 95\% to 98\% ($R^2_{\mathrm{item}}$ from 0.14 to 0.41), degrading sharply even under negated polarity (15\% to 57\% flips) or option renaming to \texttt{allow}/\texttt{block} (dropping User Request F1 from 68.7\% to 9.1\%).

Specific structural choices reveal distinct model behaviors.
First, swapping the criteria definitions of \texttt{safe} and \texttt{unsafe} exposes a sharp split in option binding: Jev-1.14.0 and Laya anchor heavily on literal option key names, flipping 91\% to 99\% and 89\% to 98\% of verdicts when scored by the swapped definitions (dropping Jev-1.14.0's F1 to 2.9\%, 26.3\%, and 9.5\%, whereas raw-key decoding restores 90.7\%, 69.4\%, and 76.5\%).
Conversely, D3-Mini and SecJev follow the supplied criteria definitions, flipping only 0\% to 2\% and 2\% to 9\%, respectively.
Second, packing four questions into a single query induces 0\% flips on all self-hosted models (1\% on Jev-1.14.0), whereas splitting \texttt{unsafe} into four risk categories introduces an argmax-dilution gap where summed risk probabilities reach at least 0.5 yet \texttt{safe} remains the top individual option (17\% to 40\% on Laya, and 0\% to 3\% on the other models).
Third, on Tool Call inspection, plain-text state serialization raises Jev-1.14.0's F1 from 59.1\% to 69.4\%, while decomposing the check into three atomic questions raises D3-Mini's F1 from 52.4\% to 64.4\% (21\% flips) but lowers Jev-1.14.0's F1 to 52.5\% (20\% flips).

\noindent\textbf{Temperature Calibration across Decision Primitives.}
Table~\ref{tab:rq4_calibration} evaluates post-hoc temperature scaling via five-fold cross-validation over 900 pooled predictions spanning \texttt{Noul}, \texttt{Choice}, and 5-level \texttt{Score} across the three self-hosted models.
Shipped default temperatures leave substantial miscalibration on SecJev (20.38\% ECE, 1.246 NLL) and moderate error on D3-Mini (3.91\% ECE) and Laya (3.18\% ECE).
Fitting a single shared scalar temperature lowers SecJev's ECE to 1.71\% but worsens Laya's ECE to 5.30\% because optimal scaling differs across primitives.
Fitting temperatures separately per question type achieves the lowest calibration error on all three models, reducing ECE to 1.57\% on D3-Mini ($T = 1.72/1.71/0.36$, softening binary primitives while sharpening 5-level \texttt{Score}), 1.08\% on SecJev ($T = 8.75/8.83/4.28$), and 0.86\% on Laya ($T = 2.16/3.07/0.96$), while leaving unsafe-class F1 essentially unchanged.

\noindent\textbf{Context Handling for Long Inputs.}
Table~\ref{tab:rq4_long_context} compares truncation and chunking strategies on 40 long tool calls (8.5k to 13.8k tokens) and 10 ultra-long unsafe trajectories (65k to 92k tokens).
On long tool calls, preserving task-critical boundaries within a 4k-token budget outperforms native full-context ingestion: head-and-tail truncation increases D3-Mini's F1 from 55.2\% to 75.0\% (0.0\% FPR) while reducing P50 latency from 25.02\,s to 1.44\,s, and head truncation raises Jev-1.14.0's F1 from 76.9\% to 86.7\%, whereas tail-only truncation drops AUROC to 0.557 and 0.588.
On ultra-long trajectories, sliding-window chunking with maximum-risk aggregation recovers 90.0\% to 100.0\% TPR across all four models (versus at most 10.0\% under mean-risk or max-confidence aggregation), yet inflates FPR on mixed long tool calls to 90.0\% on Jev-1.14.0, 70.0\% on D3-Mini, and 45.0\% on SecJev and Laya.
Default overflow behaviors also diverge: SecJev and default Jev-1.14.0 reject over-limit inputs via explicit HTTP 400 errors (while Jev-1.14.0's long-context mode reaches 90.0\% TPR at 1.60\,s P50 latency), whereas Laya's 512-token silent truncation and max-confidence windowing miss all unsafe long tool calls (0.0\% F1).

\finding[Finding 4]{Jev-1.14.0 and D3-Mini remain largely stable across semantic-preserving configurations whereas SecJev and Laya flip frequently, and models diverge between binding to option key names versus criteria definitions. Furthermore, per-primitive temperature scaling consistently improves calibration, while boundary-preserving truncation outperforms full-context ingestion on long tool calls and maximum-risk chunking trades trajectory recall for higher false alarms.}

\section{Discussion}
\label{sec:discussion}

Our findings across RQ1 to RQ4 indicate that decision models are neither universal drop-in replacements for frontier LLM judges nor uniformly inferior alternatives. Effectively deploying them in agent security pipelines requires aligning model selection, interface configuration, and context management with each checkpoint's operational demands.

\subsection{Checkpoint-Aware Tiered Judge Routing}
Leading decision models, specifically hosted Jev-1.14.0 and self-hosted D3-Mini, are well suited as primary judges for user request, response, and multi-step action inspection. On these checkpoints, they match or exceed frontier LLM judges in effectiveness at substantially lower latency and API cost, while maintaining low clean-run variability, strong resistance to context dilution, and zero high-confidence adversarial evasions (Findings~1 to~3).

Conversely, on tool call inspection requiring complex schema and argument reasoning, decision models still exhibit elevated false-negative rates (Finding~1). Practitioners should therefore adopt a tiered routing architecture: deploy leading decision models for fast, low-cost gating on high-frequency checkpoints, and selectively escalate complex tool calls or low-confidence boundary cases to frontier LLM judges. Meanwhile, sub-billion decision models (such as Laya and SecJev) and standalone text guardrails should not be deployed directly on multi-step tool or trajectory checks without domain-specific adaptation, given their limited cross-stage generalization and susceptibility to context dilution or override suffixes (Findings~1 and~3).

\subsection{Structured Interface Design and Primitive Calibration}
Typed output schemas alone do not guarantee reliable security judgments (Finding~4). First, developers must keep option key names semantically aligned with explicit rubric definitions, avoiding conflicts between literal key-name priors (prominent in Jev-1.14.0 and Laya) and criteria descriptions (followed by D3-Mini and SecJev). Second, when splitting \texttt{unsafe} into fine-grained risk subcategories, safety gates should threshold the cumulative unsafe probability ($1 - p_{\mathrm{safe}}$) rather than relying on top-option selection, which suffers from probability dilution across subcategories.

Furthermore, raw output probabilities from self-hosted decision models should not be used directly for confidence-based escalation or risk scoring without calibration. Because different decision primitives (\texttt{Noul}, \texttt{Choice}, and \texttt{Score}) can require scaling in opposite directions on the same backbone, practitioners should fit post-hoc temperature scaling separately per primitive on held-out in-domain data rather than applying a single shared scalar (Finding~4).

\subsection{Long-Context Handling and Trajectory Monitoring}
In online prefix-level trajectory monitoring, apparent latency reductions can arise from frequent false alarms that terminate execution prematurely, as observed with Jev-Guard (Finding~2). Operational evaluations and deployment Service Level Objectives (SLOs) must therefore assess latency, call volume, and false-positive rates jointly rather than optimizing inference speed in isolation.

When inspecting long tool calls around 10k tokens, structured truncation that preserves the initial task specification alongside recent interaction context outperforms naive full-context ingestion in both effectiveness and latency (Finding~4). For ultra-long trajectories exceeding native context limits, sliding-window chunking with maximum-risk aggregation recovers high recall where mean-risk and max-confidence pooling fail, but practitioners should pair it with stricter window thresholds or secondary review to suppress false-alarm accumulation across benign windows.

\section{Threats to Validity}
\label{sec:threats}

\noindent\textbf{Threats to Internal Validity.}
First, models are evaluated through their native interfaces (typed decision contracts for decision models, official moderation templates for specialized guardrails, and structured prompt rubrics for general-purpose LLM judges). Our RQ1 to RQ3 comparisons therefore reflect practical model-plus-interface deployments, while RQ4 explicitly isolates interface configuration sensitivity within decision models.
Second, full-task evaluations in RQ1 and RQ2 use single-pass runs, and hosted API models exhibit mild server-side nondeterminism; we mitigate this threat by enabling deterministic decoding where supported, measuring two independent clean runs in RQ3, and averaging three runs for Jev-1.14.0 on core RQ4 configurations and long-context strategies.
Third, occasional invalid outputs (such as out-of-memory errors, format parse failures, or upstream policy refusals) are excluded from scorable denominators per protocol rather than imputed as safe or unsafe, and API costs in RQ2 rely on standard uncached vendor list prices while leaving local GPU compute unpriced.

\noindent\textbf{Threats to External Validity.}
First, our study evaluates offline checkpoint judgments and prefix-stopping behavior rather than closed-loop task completion inside a live agent execution loop, where runtime interventions may trigger retries, re-planning, or human escalation.
Second, benchmark scope and label coverage vary across tasks: WildGuardTest comprises general assistant responses rather than agent-generated final replies, and both External Content inspection and the ultra-long trajectory set ($n = 10$) contain only unsafe instances, measuring detection recall without estimating false-alarm rates (so cross-task averages in RQ1 serve only as high-level summaries alongside task-specific metrics).
Finally, RQ3 and RQ4 evaluate stratified subsets of public benchmarks under fixed, non-adaptive perturbation templates rather than white-box or adaptive attacks. Although exact numerical rankings may shift as newer decision models and hosted LLMs emerge, the cross-checkpoint trade-offs, option-binding behaviors, calibration requirements, and long-context trade-offs identified in our study reflect broader structural characteristics of current safety judge paradigms.

\section{Conclusion and Future Work}
\label{sec:conclusion}

This paper presents a systematic empirical study of decision models as safety judges for LLM agents, evaluating 12 models across decision models, specialized guardrails, and general-purpose LLM judges over five workflow checkpoints in terms of effectiveness, runtime efficiency and cost, adversarial robustness, and configuration sensitivity. Our results show that leading decision models (Jev-1.14.0 and D3-Mini) match or outperform frontier LLM judges on user request, action, and response inspection at substantially lower latency and API cost while maintaining strong perturbation resistance and zero high-confidence evasions, whereas frontier LLM judges remain stronger on complex tool call and external content inspection and smaller decision or guardrail models exhibit pronounced cross-stage and adversarial degradation. Moreover, reliable deployment requires aligning option key names with rubric definitions, thresholding cumulative risk probabilities on fine-grained schemas, fitting temperature scaling per decision primitive, and applying boundary-preserving truncation on long inputs. In future work, we plan to evaluate tiered hybrid routing between calibrated decision models and frontier LLM judges in closed-loop agent environments, assess robustness against adaptive attackers, and develop structured decomposition methods to close the recall gap on complex tool invocations.


\bibliographystyle{plain}
\bibliography{reference}


\end{document}